\documentclass[lettersize,journal]{IEEEtran}
\usepackage{amsmath,amsfonts}
\usepackage{algorithmic}
\usepackage{algorithm}
\usepackage{array}
\usepackage[caption=false,font=normalsize,labelfont=sf,textfont=sf]{subfig}
\usepackage{textcomp}
\usepackage{stfloats}
\usepackage{url}
\usepackage{verbatim}
\usepackage{graphicx}
\usepackage{cite}
\usepackage{xcolor}
\usepackage{multirow}
\usepackage{booktabs}
\usepackage{array}
\usepackage{makecell}
\usepackage{pdflscape}
\usepackage{xr}
\usepackage{hyperref}
\usepackage{dsfont}
\begin{document}

\title{HetNanoSAM2: Foundation Model-Based Nanoparticle Segmentation and Tracking for Nanomanufacturing }

\author{Yupei Shu$^1$, Md Fahim Shahriar$^2$, Mostafa Bedewy$^{2,3,4}$, Ahmed Aziz Ezzat$^{1,\dagger}$ \vspace{-1cm}

\thanks{$^1$Department of Industrial \& Systems Engineering, Rutgers University, Piscataway, NJ 08854 USA. $^2$Department of Mechanical Engineering and Materials Science, University of Pittsburgh, Pittsburgh, PA 15261 USA. $^3$Department of Chemical and Petroleum Engineering, University of Pittsburgh, Pittsburgh, PA 15261 USA. $^4$Department of Bioengineering, University of Pittsburgh, Pittsburgh, PA 15261 USA. $^\dagger$Correspondence: aziz.ezzat@rutgers.edu}
\thanks{This work is supported by the U.S. National Science Foundation (Award Numbers: 2414050 and 2414051)}
}

\markboth{
}
{Shell \MakeLowercase{\textit{et al.}}: A Sample Article Using IEEEtran.cls for IEEE Journals}

\maketitle
 
\begin{abstract}
Automated nanoparticle segmentation and tracking in \textit{in-situ} environmental transmission electron microscopy (E-TEM) videos are critical for nanomanufacturing process monitoring and control. However, E-TEM videos of nanoparticle populations pose significant challenges to existing segmentation and tracking methods, including noisy backgrounds, low contrast, substantial heterogeneity in particle sizes and morphologies, and complex temporal dynamics. 
We propose HetNanoSAM2, 
a one-shot semi-supervised foundation model-based method that is fine-tuned using physics-guided synthetic video generation and initialized through a one-time user prompt.  
HetNanoSAM2 incorporates a particle-wise temporal dynamics module to maintain particle identities across frames and extract physical features that serve as quantitative proxies for nanomanufacturing process quality. 
Experiments on real-world E-TEM videos of nanocatalyst formation for carbon nanotube growth demonstrate the effectiveness of HetNanoSAM2 in automating high-quality nanoparticle segmentation and tracking. \vspace{-0.25cm}
\end{abstract}

\begin{IEEEkeywords}
Electron microscopy, foundation models, nanomanufacturing, process monitoring, segmentation, tracking. \vspace{-0.25cm}
\end{IEEEkeywords}

\section*{Note to Practitioners}
Manual analysis of \textit{in-situ} 
E-TEM videos in nanomanufacturing process monitoring is labor-intensive and increasingly challenging due to the heterogeneous sizes and morphologies of nanoparticle populations and their complex dynamics. This paper presents HetNanoSAM2, a machine learning method for automated nanoparticle segmentation and tracking that requires minimal human intervention and modest labeled data requirements. Its outputs enable an accurate characterization of the spatial and temporal dynamics of nanoparticle populations, in support of automated process monitoring and control.

\section{Introduction}
\label{sec:intro}
Accurate nanoparticle segmentation and tracking  
in \textit{in-situ} environmental transmission electron microscopy (E-TEM) videos is essential for 
nanomanufacturing process characterization and monitoring \cite{aziz2020machine, horwath2020understanding}. In carbon nanotube (CNT) manufacturing, which is the motivating application of this work, the physical characteristics of catalyst nanoparticle populations, such as particle locations, sizes, shapes, 
are determinants of catalytic activity, 
lifetime, CNT density, and collective growth behavior, which define the overall evolution and self-organization during the process \cite{cuenya2010synthesis,bedewy2009,bedewy2011,bedewy2012,bedewy2013,Lee_2021_boosting}.

\IEEEpubidadjcol

\begin{figure}
\centering
\subfloat{\includegraphics[width=3.5in ]{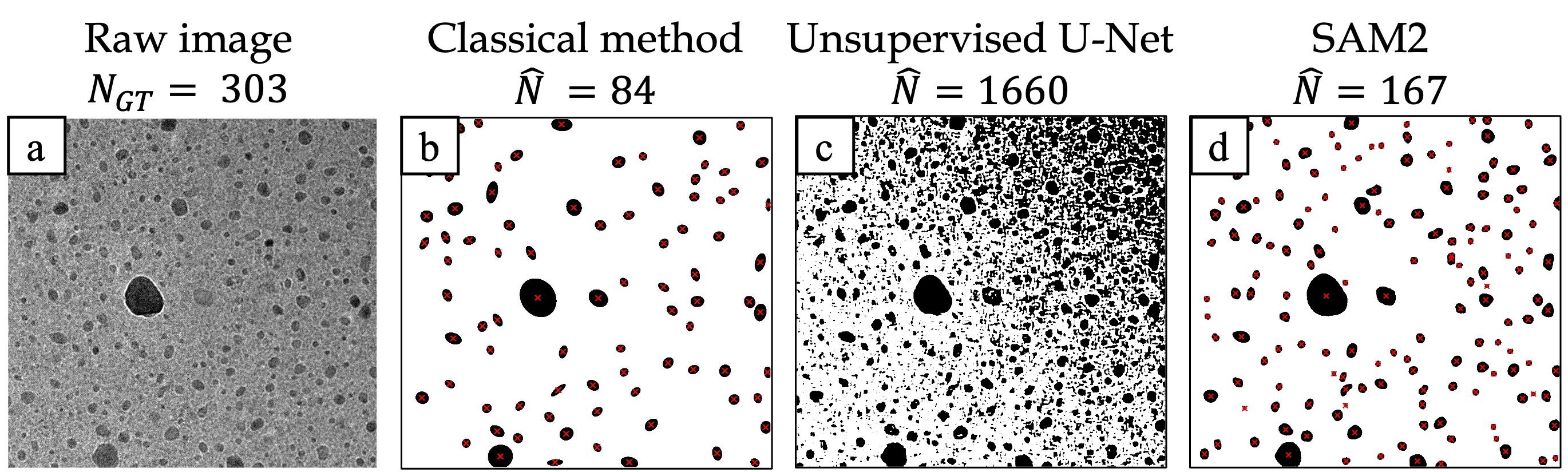}}
\caption{(a) Raw E-TEM image of nanoparticle populations, with heterogeneous particle distribution and size ($N_{GT} = 303$ particles); (b)  Unsupervised segmentation results (binary masks) 
using three representative methods. 
\vspace{-0.5cm}
}
\label{fig1_seg_result}
\end{figure}

Yet, monitoring nanoparticles from E-TEM videos presents several significant challenges \cite{park2021data}. \textit{First,} manual annotation is labor-intensive, requiring frame-by-frame examination. 
This significantly limits the utility of  
supervised learning approaches with large labeled training data requirements. \textit{Second,} E-TEM images of thin catalyst films (e.g., Fe, Co, or Ni) acquired under the high-temperature, reactive conditions used for CNT synthesis often exhibit background noise, weak particle contrast, and local intensity variations. As shown in Fig.~\ref{fig1_seg_result}(a), particles within a single frame vary in size, shape, and contrast. During dewetting, newly emerging particles can be difficult to distinguish from the background, and even visible particles can have boundaries that are difficult to delineate. \textit{Third,} changes in particle size, shape, and contrast between frames make it difficult to track individual particles over time. Accurate segmentation is therefore needed to quantify particle size and shape in each frame, while accurate tracking determines how such properties evolve for individual particles.

Existing particle image and video segmentation methods have shown promising results on 
particle imaging datasets characterized by relatively flat backgrounds\cite{park2012segmentation}, consistent particle intensities \cite{horwath2020understanding}, limited variation in particle sizes \cite{park2012segmentation} and geometrically similar particle shapes \cite{horwath2020understanding}. However, their performance can deteriorate when applied to \textit{in situ} E-TEM videos exhibiting substantial heterogeneity in particle sizes, morphologies, and imaging conditions. Fig.~\ref{fig1_seg_result}(b-d) show examples from a classical image processing method\cite{qian2017identifying}, an unsupervised U-Net deep learning architecture\cite{vyas2022tutorial}, and zero-shot segmentation using a pretrained foundation model, SAM2  \cite{ravi2025sam}. As shown in these examples, these methods produce 
inaccurate nanoparticle counts and overly simplified shapes. 

To address these challenges, we propose HetNanoSAM2, a foundation-model-based framework for automated nanoparticle segmentation and tracking in E-TEM videos. HetNanoSAM2 is designed to accommodate noisy imaging conditions, weak contrast, heterogeneous particle populations, and complex temporal dynamics, under limited data annotation requirements. We adopt a semi-supervised video semantic segmentation setting, in which each pixel in subsequent frames is classified as nanoparticle foreground or background given the manual annotation of the first frame. Following this one-time user-prompt initialization,
the framework integrates physics-guided synthetic video generation, \textit{one-shot adaptation} of SAM2 through parameter-efficient fine-tuning, and particle-level temporal tracking. Experiments on real-world E-TEM videos demonstrate its effectiveness in segmenting and tracking nanoparticles, and extracting 
quantitative process features that directly inform automated process monitoring.

The remainder of this paper is organized as follows. Section \ref{sec:literature review} reviews related segmentation and tracking methods, while Section \ref{sec:data} introduces the E-TEM data. Section \ref{sec:method} presents the building blocks of HetNanoSAM2. 
Section \ref{sec:results and discussion} evaluates the proposed framework and discusses its implications for automated process monitoring. Section \ref{sec:conclusion} concludes the paper and highlights future directions.

\section{Literature Review}
\label{sec:literature review}

\subsection{Image-Based Particle Segmentation Methods}
\label{sec:NP image seg review}

Image-based particle segmentation methods can be broadly categorized into three groups: (\textit{i}) classical computer vision methods, (\textit{ii}) deep learning approaches, and (\textit{iii}) vision foundation models. Classical image processing methods have been widely used for nanoparticle segmentation, including 
thresholding\cite{noval2023temas},
watershed transform\cite{lin2006comparison}, 
active contour\cite{chan2001active}, 
 graph-based methods\cite{shi2000normalized},  
 and hybrid methods thereof\cite{qian2017identifying}.
 Despite their utility, these methods 
can be sensitive to noise, weak contrast, and parameter selection \cite{bell2022trainable}. Consequently, as noted in \cite{aziz2020machine}, different frames in a video sequence, especially in the presence of complex temporal dynamics, may require image-specific parameter tuning, limiting the scalability of these methods to longer and more complex E-TEM videos.

Deep learning (DL) methods, in contrast, learn image representations directly from training data. 
Table~\ref{tab:np_image_seg_dl_review} summarizes representative DL methods for image-based particle segmentation, with emphasis on their data requirements and characteristics. These methods have primarily been evaluated on platinum- or gold-based nanoparticle datasets with relatively clean backgrounds and homogeneous particle characteristics, including well-defined boundaries, high foreground-background contrast, and approximately circular shapes. Importantly, the vast majority of these methods are supervised learning approaches, i.e., they require fully annotated training data, which can be costly to obtain for large-scale E-TEM videos. Unsupervised approaches \cite{vyas2022tutorial,saaim2022search}, in contrast,  have shown limitations under substantial particle and imaging heterogeneity, as illustrated by the motivating results in Fig.~\ref{fig1_seg_result}(b-d).

\begin{table}
\centering
\caption{Data characteristics of representative DL-based nanoparticle image segmentation methods.
}
\label{tab:np_image_seg_dl_review}
\renewcommand{\arraystretch}{1.2}
\large
\resizebox{.5\textwidth}{!}{
\begin{tabular}{
                >{\centering\arraybackslash}m{1.7cm}
                >{\raggedright\arraybackslash}m{1.9cm}
                >{\raggedright\arraybackslash}m{1cm}
                >{\raggedright\arraybackslash}m{4.3cm}
                >{\raggedright\arraybackslash}m{1.5cm}
                >{\raggedright\arraybackslash}m{4.2cm}}
\toprule
\textbf{Year} & \textbf{Method} & \textbf{Type} & \textbf{Data requirement} & \textbf{Material} & \textbf{Data characteristics} \\
\midrule
2018\cite{madsen2018deep} & FCN + U-Net & S & 500 synthetic images & Au & Similar particle size at the atom level \\
\hline
2019\cite{zhang2019spherical} & Mask R-CNN & S & 200 TEM images 
with manual labels & - & Spherical, clear FG--BG intensity difference and similar particle size \\
\hline
2020\cite{horwath2020understanding} & U-Net-based & S & 2400 E-TEM images 
with pseudo labels & Au & Flat BG and clear particle boundaries \\
\hline
2022\cite{saaim2022search} & U-Net 3+ & S / U & 150 BF-TEM images 
containing 3629 annotated nanoparticles & Pt, Au & Flat BG and clear particle boundaries \\
\hline
2022\cite{wang2022tesn} & TESN & S & 104 TEM images containing 2169 nanoparticles with manual labels & Au & Clear FG--BG intensity difference and similar particle size \\
\hline
2022\cite{dee2022automated} & CNNs & S & $>$15,000 E-TEM images with manual labels & Fe & Heterogeneous size, shape, and contrast \\
\hline
2025\cite{chen2025interfacial,vyas2022tutorial} & U-Net-type CNN & U & 200 TEM images & Pt & Flat BG and clear particle boundaries \\

\bottomrule
\end{tabular}
}
\par\vspace{4pt}
\parbox{.5\textwidth}{\footnotesize
\textit{Note:} S = supervised; U = unsupervised; Au = gold; Pt = platinum; FG = foreground; BG = background.}
\par\vspace{-12pt}
\end{table}

Recently, vision foundation models (VFMs) have demonstrated strong segmentation ability in zero-shot settings. A prominent example is the Segment Anything Model (SAM)\cite{kirillov2023segment},  which is pretrained on a large-scale dataset with more than one billion masks and can segment objects using prompts such as points, bounding boxes, or masks. However, its performance can be sensitive to prompt quality, especially for complex-shaped objects. Consequently, SAM-based approaches for unsupervised particle segmentation often rely on prompt engineering or automatic prompt generation 
\cite{era2025unsupervised,zhou2025particlesam}.

Recent studies have explored fine-tuning SAM for domain-specific segmentation, reducing reliance on image-specific prompt tuning. This includes full-parameter fine-tuning \cite{shabeeb2026sam}, parameter-efficient adaptation
\cite{chen2023sam}, low-rank adaptation \cite{hu2022lora,chen2025samora}, and learned prompt-based strategies \cite{chen2023sam,he2024adapting}. 
Yet, the effectiveness of these strategies is still limited when particles vary in size, shape, contrast,  
or evolve intricately over time. 
Thus, parameter-efficient VFM adaptation for heterogeneous particle segmentation and tracking remains under-examined.

\subsection{Video-Based Particle Segmentation and Tracking Methods}
\label{sec:NP video seg review}

Video segmentation extends image segmentation by accounting for between-frame dependencies to reduce unrealistic fluctuations in particle count, and track individual particles over time. 
Existing video-based particle segmentation methods can be broadly classified into three categories. The first combines frame-wise segmentation with a separate tracking algorithm \cite{liu2024dynamics, yuan2025segment}. 
A key limitation thereof is the reliance of tracking performance on segmentation quality; missed or false detections propagate to the particle-association stage, compromising trajectory reconstruction and tracking performance.

The second category integrates temporal information into the segmentation model by learning spatiotemporal features from video sequences 
\cite{kaur2026semi}. 
However, such an approach requires large annotated video datasets. 
The third category comprises VFMs for video segmentation and tracking, including SAM2 \cite{ravi2025sam} and SAM3 \cite{carion2025sam} which support promptable, and text-guided segmentation and tracking.  
These methods still struggle on highly complex imaging data, such as our E-TEM videos (Recall Fig.~\ref{fig1_seg_result}(d)).

\section{Data Description}
\label{sec:data}

The \textit{in situ} E-TEM data used in this study were collected using an FEI Titan 80--300 field-emission environmental transmission electron microscope equipped with an objective-lens aberration corrector at the Center for Functional Nanomaterials at Brookhaven National Laboratory. The catalyst sample consisted of a 1~nm Fe film sputter deposited onto a 10~nm Al$_2$O$_3$ support on 30~nm thick silicon nitride (Si$_3$N$_4$) membranes. After the sample was loaded, the E-TEM chamber was pumped to a base pressure below $10^{-5}$~Torr, and the electron beam acceleration voltage was maintained at 300~kV.

\begin{figure*}
\centering
\subfloat{\includegraphics[trim = 0 .5cm 0 0, width=7in]{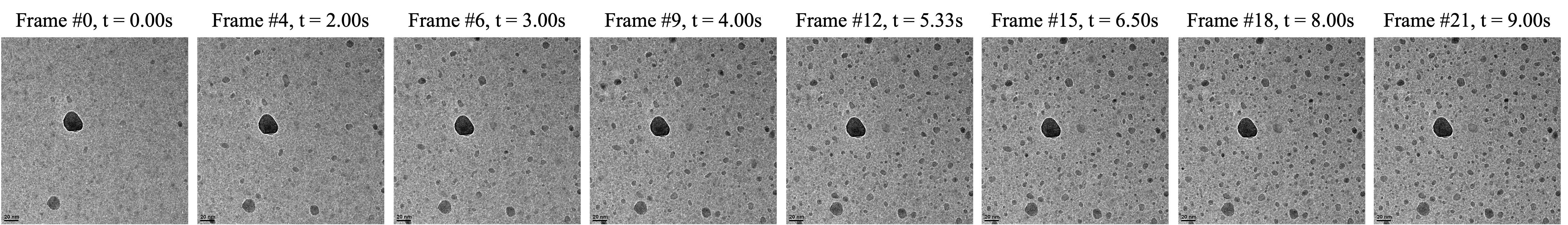}
}
\caption{Eight frames (out of 22 images) from the E-TEM imaging \textit{Dataset 1}, showing significant heterogeneity in particle size, distribution, and density.} 
\label{real_example_data}
\end{figure*}

Two imaging datasets were acquired, each from a separate experiment. In the first experiment, the sample was heated to 750~$^\circ$C under 40~mTorr of H$_2$ and held for 15~min before the carbon precursor gas, C$_2$H$_2$, was introduced, increasing the total pressure to 50~mTorr. \textit{Dataset 1} is a video of 22 frames collected over 9~s right after C$_2$H$_2$ introduction. Fig.~\ref{real_example_data} shows eight representative frames. All frames in \textit{Dataset 1} were manually annotated for evaluation. In the second experiment, no reducing gas was introduced while the sample was heated to 750~$^\circ$C. The carbon precursor gas, C$_2$H$_2$, was introduced at 20~mTorr immediately after the sample reached 750~$^\circ$C. Both experiments used a heating rate of 100~$^\circ$C per minute. \textit{Dataset 2} is a video of 52 frames spanning 12.75~s, recorded after C$_2$H$_2$ introduction. The video began immediately after the electron beam was moved to a new location on the sample. Unlike \textit{Dataset 1}, \textit{Dataset 2} is unlabeled, with manual reference centroids available only for the final frame.

\section{Proposed Method: HetNanoSAM2}
\label{sec:method}
\begin{figure}
\centering
\subfloat{\includegraphics[trim = 0 0.5cm 0 0, width=.49\textwidth]{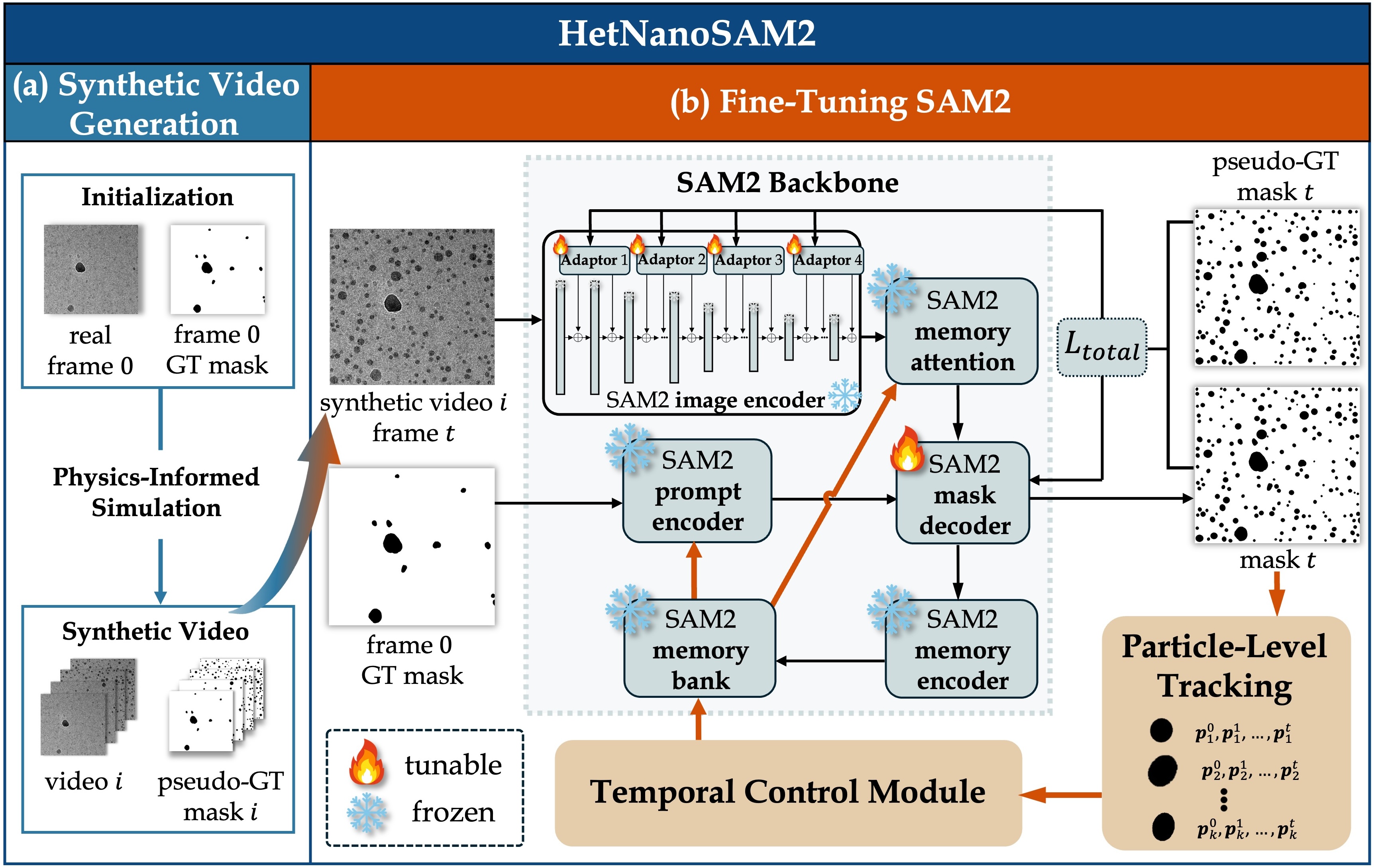}}
\caption{Overall workflow of HetNanoSAM2: 
(a) physics-guided synthetic video generation, 
(b) fine-tuning for particle segmentation and tracking. 
\vspace{-0.5cm}
}
\label{workflow}
\end{figure}

Fig.~\ref{workflow} is a high-level overview of HetNanoSAM2, comprising two stages: (a) Physics-guided synthetic video generation for constructing realistic pseudo-ground-truth (pseudo-GT) binary masks; and (b) Fine-tuning of SAM2 using the pseudo-GT masks, augmented with a temporal control (TC) module. We first briefly review the SAM2 backbone in Section \ref{sec:method_background}, followed by a detailed description 
of HetNanoSAM2.

\subsection{Background: SAM2 backbone}
\label{sec:method_background} 

\subsubsection{SAM2}
\label{sec:SAM2}

SAM2~\cite{ravi2024sam} consists primarily of an image encoder, a prompt encoder, a mask decoder, and a memory module. 
The image encoder extracts visual features from the input frame, while the prompt encoder converts user-provided prompts, such as points, boxes, or masks, into embeddings. 
The mask decoder integrates the image and prompt embeddings to produce segmentation masks. For video segmentation, SAM2 introduces a memory mechanism consisting of a memory encoder, memory bank, and memory attention. 
After a frame is segmented, the memory encoder converts its image features and predicted mask into compact memory representations that are stored in the memory bank. 
For subsequent frames, memory attention retrieves relevant historical information and integrates it with the current-frame features, thereby supporting temporally consistent segmentation.

\subsubsection{Parameter-Efficient Fine-Tuning}
\label{sec:Adaptor}
Parameter-efficient adaptation 
fine-tunes pretrained VFMs to domain-specific tasks. 
A common strategy is to insert lightweight adaptors into transformer blocks while keeping most pretrained parameters frozen~\cite{liu2023explicit,chen2023sam,chen2024sam2}.  SAM2-Adapter~\cite{chen2024sam2}, for example, introduces four adaptors into the hierarchical stages of the Hiera-L image encoder~\cite{ryali2023hiera}. Each adaptor performs a lightweight feature transformation, allowing task-specific representations to be learned. 
HetNanoSAM2 builds on this parameter-efficient adaptation strategy, as shown in Fig.~\ref{workflow}.

\subsubsection{SAM2 Backbone in HetNanoSAM2}
\label{sec:HetNanoSAM2 adaptors}
Following SAM2-Adapter~\cite{chen2024sam2}, we introduce four lightweight adaptors into the hierarchical stages of the SAM2 image encoder. Each adaptor is a two-layer multilayer perceptron (MLP) comprising two linear projections separated by a GELU activation. Given an intermediate feature $X_s$ in encoder stage $s$, the corresponding adaptor $A_s(\cdot)$ produces a corrected feature, denoted as $\tilde{X}_s$: 
\begin{equation}
\widetilde{X}_s
=
X_s+A_s(X_s),
\end{equation}
such that $A_s(X_s)$ is defined as follows: 
\begin{equation}
A_s(X_s)
=
W_{2,s}\,
\mathrm{GELU}
\left(
W_{1,s}X_s
\right).
\end{equation}
Here, $W_{1,s}$ and $W_{2,s}$ are learnable weight matrices of the two linear layers that project the input features into a lower-dimensional space and restore the original feature dimension, respectively. 
The pretrained parameters of the image encoder, prompt encoder, memory encoder, and memory attention module remain fixed, while the four adaptors and mask decoder are optimized using the binary cross-entropy loss, $L_{\mathrm{BCE}}$, between the predicted probability map and the pseudo-GT mask:
\begin{equation}
L_{\mathrm{BCE}}
=
-\frac{1}{HW}
\sum_{i=1}^{HW}
\left[
y_i\log p_i+
(1-y_i)\log(1-p_i)
\right],
\end{equation}
where $H$ and $W$ denote the height and width of the predicted mask, respectively, $p_i$ is the predicted foreground probability in pixel $i$, and $y_i \in \{0,1\}$ is the corresponding pseudo-GT label, with 1 (or 0) indicating foreground (or background).

\subsection{HetNanoSAM2}
\label{sec:HetNanoSAM2}
HetNanoSAM2 requires manual annotation of only the first frame, which contains a small number of particles (See Fig.~\ref{real_example_data}). Initialized by this annotated frame, a physics-guided video generation method produces synthetic E-TEM-like videos and correspondent pseudo-GT masks. These synthetic data are used to fine-tune SAM2 through a parameter-efficient adaptation strategy. During inference, a temporal control (TC) module is introduced to convert the predicted segmentation masks into particle-level trajectories, and promote temporal consistency in particle tracking across frames. We explain the generalized formulations and procedures of each of these components. Their specific parameter settings are provided in Section S2 of the supplementary material appended to this article. Implementation details, including a step-by-step procedure and corresponding software codes, are described in 
Section S3 of the supplementary material.

\begin{figure}
\centering
\includegraphics[width=3.5in]{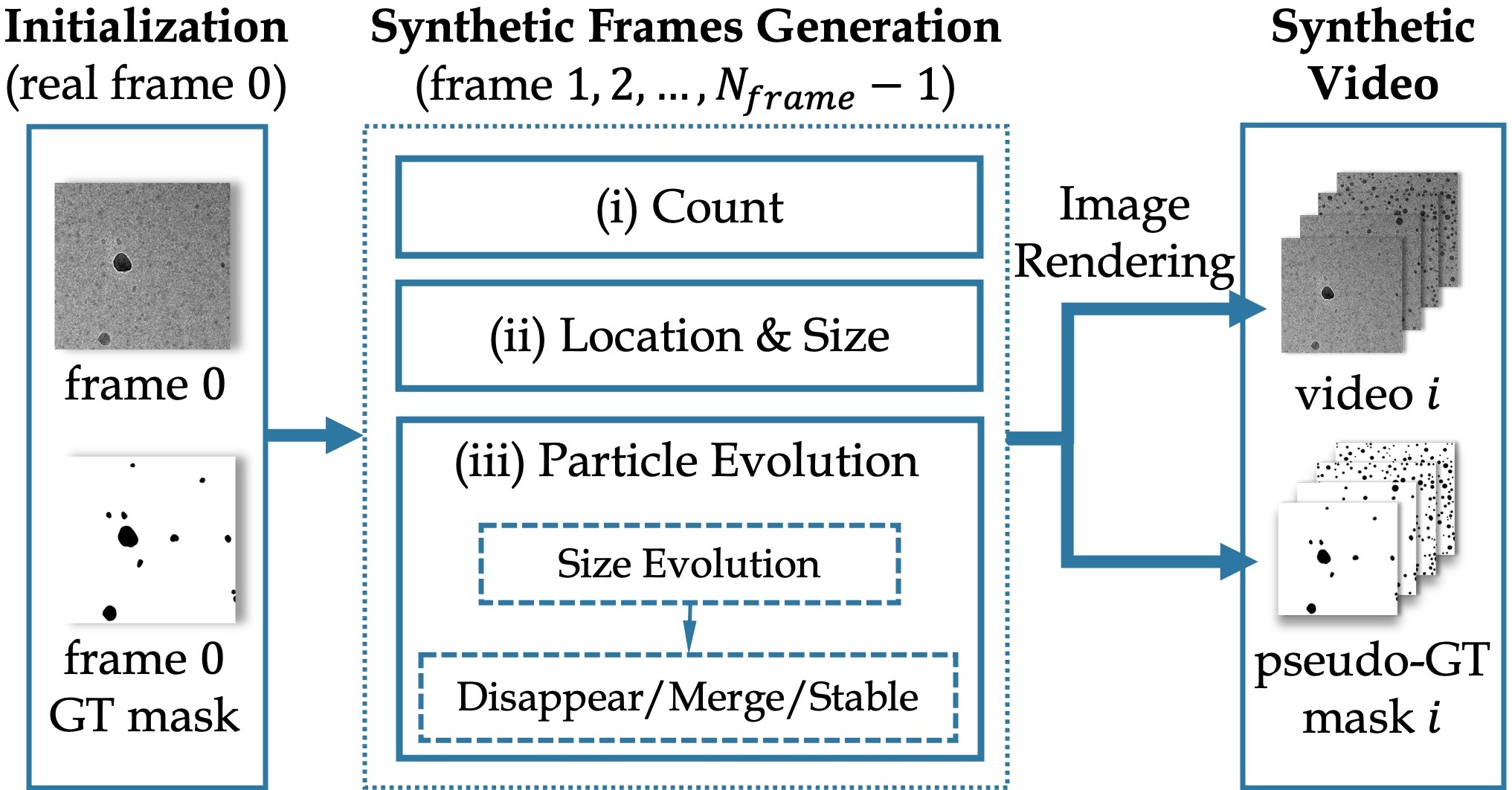}
\caption{Workflow of the physics-informed synthetic heterogeneous video generation method. 
}
\vspace{-.4cm}
\label{method-syn gen}
\end{figure}

\subsubsection{Physics-Guided Synthetic Video Generation}
\label{sec:syn_data}
We develop a physics-guided synthetic video generator that reproduces the count, size, morphological, spatial, temporal, and imaging characteristics of a nanomanufacturing process. 
As illustrated in Fig.~\ref{method-syn gen}, the framework consists of three stages: ({1}) initialization, 
({2}) physics-informed particle simulation, and ({3}) 
generation of synthetic E-TEM frames and pseudo-GT masks.

\paragraph{Initialization}
Each synthetic sequence is initialized from one real E-TEM frame $I_0$ and its manually annotated binary mask $M_0$. The image provides the background morphology and imaging texture, while connected-component analysis of $M_0$ identifies the initial particle population $\mathcal{PP}_0=\{\mathcal{P}_1,\ldots,\mathcal{P}_{N_0}\},$
where $N_0$ is the initial particle count. Each connected component provides its centroid, area, and equivalent radius, representing the initial configuration. Let $H$ and $W$ denote the height and width of $I_0$, respectively. The image domain is defined as $\Omega_I=\{1,\ldots,H\}\times\{1,\ldots,W\}$.

\paragraph{Physics-informed particle simulation} Particle locations and sizes are generated following physical-statistical laws that have been experimentally validated in prior studies. Specifically, for frames $q=1,\ldots,N_{\mathrm{frame}}-1$, particles are simulated according to three coupled simulators for (\textit{i}) particle count, (\textit{ii}) particle location and size, and (\textit{iii}) particle-level evolution. 
We explain each below. Hereinafter, the physical time associated with frame $q$ is $t_q=t_0+\frac{q}{f_{\mathrm{fps}}},$
where $t_0$ is the time of the initial frame, and $f_{\mathrm{fps}}$ is the frame rate.

\textit{(i) Particle count simulator:}
Motivated by experimentally observed catalyst-particle evolution physics~\cite{bedewy2016measurement}, the particle count evolution, $n_p(t)$, is modeled using a logistic trajectory:
\begin{equation}
n_p(t)=
\frac{\alpha}
{1+\exp[-k(t-\tau)]},
\end{equation}
where $\alpha$ is the asymptotic population size, $k$ controls the
growth rate, and $\tau$ controls the temporal shift. Because each synthetic sequence begins with $N_0$ manually identified particles, $\tau$ is calibrated
to satisfy $n_p(t_0)=N_0.$
For each frame $q$, a target count $N_q$ is sampled around the logistic trajectory
subject to $|N_q-n_p(t_q)|\leq B_N,$ and $N_q-N_{q-1}\leq\Delta N_{\max}^{+},$
where $B_N$ bounds deviations from the logistic trajectory and
$\Delta N_{\max}^{+}$ limits frame-to-frame increases in particle count.

\textit{(ii) Particle location and size simulator:}
To reproduce the evolving size heterogeneity typical of nanoparticle populations, particle sizes are represented by three groups,  $c\in\{\mathrm{small~(S)},\mathrm{medium~(M)},\mathrm{large~(L)}\}.$ The fraction of particles belonging to group $c$ at time $t$ is: 
\begin{equation}
p_c(t)=\frac{N_c(t)}{N(t)},
\qquad
\sum_c p_c(t)=1,
\end{equation}
where $N_c(t)$ and $N(t)$ denote the group-specific and total particle counts,
respectively. 
These counts are estimated from an unlabeled reference E-TEM video using a standard, computationally inexpensive computer vision algorithm \cite{qian2017identifying}. The resulting counts determine the time-varying group proportions $p_c(t),$ while the detected particle area sizes provide group-specific equivalent-radius information, denoted by $\mathcal{R}_c$, to characterize size variability within each group, and a single particle's equivalent-radius $r_{\mathrm{eq}}=\sqrt{\frac{A}{\pi}}$ is computed from its segmented area size $A$. We use \textit{Dataset 1} to calibrate these quantities and evaluate the transferability of the resulting size distribution model on the unlabeled video in \textit{Dataset 2}.

A newly simulated particle $m$ first samples a size group according to $p_c(t)$ and then samples its initial equivalent-radius $r_m=r_m^0$ uniformly from the group-specific radius range $\mathcal{R}_c$. 
Each simulated particle is then represented by a geometric shape (here, an ellipse), $\mathcal{P}_m=(\mathbf{u}_m,a_m,b_m,\theta_m),$
where $\mathbf{u}_m \in \mathbb{R}^2$ is the centroid location, $a_m$ and $b_m$ are the semi-major and
semi-minor axes, and $\theta_m$ is the orientation. The centroid, $\mathbf{u}_m$, is sampled according to a spatial acceptance probability based on a Gibbs point process model\textemdash a physical-statistical spatial model that has been shown in prior studies to adequately capture nanoparticle-formation physics \cite{aziz2020machine}: 
\begin{equation}
P_{\mathrm{birth}}(\mathbf{u_m})
\propto
\exp
\left[
-\sum_m
\omega
\left(
\frac{\sigma(t)}{d_\mathrm{mn}}
\right)^{\kappa(t)}
\right],
\end{equation}
where $d_\mathrm{mn}= \|\mathbf{u_m}-\mathbf{u_n}\|_2$ 
is the distance between the candidate particle centroid and an existing particle $n$, whereas $\omega$ controls the interaction strength, $\sigma(t)$ controls the time-varying interaction distance, and $\kappa(t)$ controls the shape of the distance-dependent interaction. 
The semi-axes are set to $a_m=\rho_a r_m, b_m=\rho_b r_m,$
where $\rho_a$ and $\rho_b$ are stochastic scaling factors that control particle shape variability. The orientation angle $\theta$ is independently sampled to introduce additional geometric diversity. The same geometry is used for synthetic image rendering and pseudo-GT mask generation.

\textit{(iii) Particle evolution simulator:}
Once a particle is simulated, it undergoes size evolution and may eventually disappear, merge with another particle, or remain stable.

\emph{Size evolution:}
Let $r_m^q$ denote the equivalent radius of particle $m$ at frame $q$. At birth, each particle is assigned one of two size-evolution trajectories: \textit{grow--stable} or \textit{stable--shrink}. A \textit{grow--stable} particle gradually increases in size before stabilizing, whereas a \textit{stable--shrink} particle initially maintains a constant size, then shrinks until it 
stabilizes at a smaller size. 
The probability of assigning particle $m$ to the \textit{grow--stable} trajectory, denoted by $p_m^\mathrm{grow}$, increases linearly with its initial radius $r_m^0$. Thus, particles born with larger sizes are more likely to follow the \textit{grow--stable} trajectory.

For a \textit{grow--stable} particle, its radius increases at a frame-wise growth rate $\tilde{\gamma}_m^q$ until reaching a maximum radius threshold $r_m^\mathrm{L}$, after which its size remains constant. Specifically, the radius update from frame $q$ to $q+1$ is defined as:
\begin{equation}
r_m^{q+1}
=
\begin{cases}
\min\left\{r_m^q(1+\tilde{\gamma}_m^q),r_m^\mathrm{L}\right\},
& r_m^q < r_m^\mathrm{L},\\
r_m^q,
& r_m^q \geq r_m^\mathrm{L}.
\end{cases}
\end{equation}

For a \textit{stable--shrink} particle, its radius initially remains constant for a duration $t_\mathrm{stable}$ before shrinking at a frame-wise rate $\tilde{\delta}_m^q$. Once its radius falls below a threshold $r_m^\mathrm{S}$, the particle either stabilizes with probability $p_s^\mathrm{stable}$ or continues shrinking until disappearance. Its radius update is defined as:
\begin{equation}
r_m^{q+1}
=
\begin{cases}
r_m^q,
& t_m^q < t_\mathrm{stable},\\
r_m^q(1-\tilde{\delta}_m^q),
& t_m^q \geq t_\mathrm{stable},\;
  r_m^q \geq r_m^\mathrm{S},\\
r_m^q,
& 0 < r_m^q < r_m^\mathrm{S},
  \text{with prob. } p_s^\mathrm{stable},\\
r_m^q(1-\tilde{\delta}_m^q),
& 0 < r_m^q < r_m^\mathrm{S},
  \text{with prob. } 1-p_s^\mathrm{stable},\\
0,
& r_m^q=0,
\end{cases}
\end{equation}
where $t_m^q$ is the time since particle $m$ is born at frame $q$.

The frame-wise growth and shrinkage rates are defined as $\tilde{\gamma}_m^q=\gamma_m^q f_{\mathrm{grow}}(r_m^q)$ and $\tilde{\delta}_m^q=\delta_m^q f_{\mathrm{shrink}}(r_m^q)$, where the baseline rates $\gamma_m^q$ and $\delta_m^q$ are sampled from normal distributions. The radius-dependent adjustment factors $f_{\mathrm{grow}}(\cdot)$ and $f_{\mathrm{shrink}}(\cdot)$ are defined relative to a prescribed reference radius $r_{\mathrm{ref}}$. Specifically, $f_{\mathrm{grow}}(\cdot)$ equals one for $r_m^q\leq r_{\mathrm{ref}}$ and increases linearly with radius above this threshold, enhancing the growth of larger particles. Similarly, $f_{\mathrm{shrink}}(\cdot)$ equals one for $r_m^q\geq r_{\mathrm{ref}}$ and increases linearly as radius decreases below this threshold, accelerating the shrinkage of smaller particles.

\emph{Disappearance:}
A particle may disappear through two mechanisms: (\textit{i}) gradual shrinkage along the \textit{stable--shrink} trajectory until it becomes invisible, or (\textit{ii}) sudden disappearance governed by a probabilistic mechanism. The latter is introduced to increase the diversity of particle disappearance and subsequent birth events in the synthetic training data.

For each particle $m$ at frame $q$, the probability of sudden disappearance is defined as:
\begin{equation}
p_m^{\mathrm{dis},q}
=
p_{\mathrm{dis}}^{c_m}
\cdot f_r(r_m^q)
\cdot f_{\mathrm{tr}}(s_m)
\cdot f_{\mathrm{age}}(t_m^q),
\end{equation}
where $p_{\mathrm{dis}}^{c_m}$ is the size-group-dependent disappearance probability, and $f_r(\cdot)$, $f_{\mathrm{tr}}(\cdot)$, and $f_{\mathrm{age}}(\cdot)$ are three additional factors based on the particle's current radius, size-evolution trajectory, and age, respectively. Here, $c_m\in\{\mathrm{S},\mathrm{M},\mathrm{L}\}$ denotes the particle's size group, $s_m\in\{\textit{grow--stable},\textit{stable--shrink}\}$ denotes its assigned size-evolution trajectory, and $t_m^q$ denotes the elapsed time since its birth, as defined previously.

The four factors are specified as follows: $p_{\mathrm{dis}}^{c_m}$ takes three discrete values, with the highest assigned to the S group and the lowest to the L group; $f_r(\cdot)$ is a step function that assigns larger values to smaller radii;  
$f_{\mathrm{tr}}(\cdot)$ takes two discrete values, assigning a higher value to the \textit{stable--shrink} trajectory; and $f_{\mathrm{age}}(\cdot)$ distinguishes newborn particles ($t_m^q=0$) from older particles ($t_m^q>0$), assigning a smaller value to newborn particles to reduce immediate disappearance. Overall, particles in a smaller size group, with smaller current radii, following the \textit{stable--shrink} trajectory, and having survived beyond their birth frame are more likely to disappear suddenly.

\emph{Merge:}
Two particles $m$ and $n$  merge if their center-to-center distance satisfies $d_{mn}<\lambda_{\mathrm{merge}}(r_m+r_n)$, where $\lambda_{\mathrm{merge}}$ is a predefined overlap threshold. The merged particle conserves the combined area of the two particles $A_{\mathrm{merge}}=A_m+A_n$, with its equivalent radius $r_{\mathrm{merge}}$ calculated from $A_{\mathrm{merge}}$. The centroid of the merged particle is determined by the area-weighted average of the two original centroids:
\begin{equation}
\mathbf{u}_{\mathrm{merge}}
=
\frac{A_m\mathbf{u}_m+A_n\mathbf{u}_n}
{A_m+A_n}.
\end{equation}

Assuming $r_m>r_n$, the merged particle inherits the shape and orientation of the larger particle $m$, with its semi-axes scaled according to the merged equivalent radius. Specifically,
$a_{\mathrm{merge}}=a_m r_{\mathrm{merge}}/r_m$,
$b_{\mathrm{merge}}=b_m r_{\mathrm{merge}}/r_m$, and
$\theta_{\mathrm{merge}}=\theta_m$.
The merged particle also inherits the age and size group of particle $m$, while its size-evolution trajectory is reassigned to \textit{grow--stable}. To prevent excessively large particles from occupying the frame, if the merged radius exceeds the maximum radius threshold $r_m^{\mathrm{L}}$, it is reduced to this threshold in the next frame.

\paragraph{Synthetic image and pseudo-GT mask generation}
\label{sec:image render}
Next, for each frame $q\geq1$, the simulated particle population
$\mathcal{PP}_q=\{\mathcal{P}_1^q,\ldots,\mathcal{P}_{N_q}^q\}$
is used to generate two spatially aligned outputs: a synthetic E-TEM image $I_q$ and its corresponding binary pseudo-GT mask $M_q$.

\emph{Synthetic image generation:} 
The simulated particle population $\mathcal{PP}_q$ is rendered into a synthetic E-TEM image $I_q$ through three sequential stages: (\textit{i}) particle visual effects, (\textit{ii}) background blending, and (\textit{iii}) imaging effects, to reproduce the heterogeneous contrast and appearance of real E-TEM images. Let $\mathcal{I}^q(\mathbf{u})\in[0,255]$ denote the grayscale intensity at pixel $\mathbf{u}\in\Omega_I$ in frame $q$, where lower and higher values correspond to darker and brighter pixels, respectively. 

In stage (i), we compute the rendered pixel intensity $\mathcal{I}_m^q(\mathbf{u})$ within interior and boundary rim of each particle. Let $\Omega_m^q\subseteq\Omega_I$ denote the elliptical region defined by particle $\mathcal{P}_m^q$, for $m=1,\ldots,N_q$. Within each $\Omega_m^q$, we first apply particle-specific intensity reductions to the initial-frame intensity $\mathcal{I}^{0}(\mathbf{u})$ using one of two reduction types. A \textit{uniform-intensity} particle receives the same reduction throughout its interior, whereas an \textit{inclusion-type} particle has a lighter outer region surrounding a darker elliptical inclusion. We then add spatially correlated Gaussian noise to the pixels within $\Omega_m^q$ to introduce internal texture and reduce the intensity within the boundary rim $\mathcal{B}_m^q=(\Omega_m^q)^{+d_m}\setminus\Omega_m^q$ to sharpen the particle contour. Here, $(\Omega_m^q)^{+d_m}$ denotes expanded elliptical region obtained by increasing both semi-axes by a rim thickness $d_m$. The frame intensity $\mathcal{I}^q(\mathbf{u})$ is then set to $\mathcal{I}_m^q(\mathbf{u})$ within each expanded particle region $(\Omega_m^q)^{+d_m}$ and to $\mathcal{I}^{0}(\mathbf{u})$ elsewhere.

In stage (ii), we blend the rendered frame with the initial real frame using a pixel-wise convex combination, i.e., $\mathcal{I}^q(\mathbf{u})\leftarrow[1-B_q(\mathbf{u})]\mathcal{I}^{0}(\mathbf{u})+B_q(\mathbf{u})\mathcal{I}^q(\mathbf{u})$, where $B_q(\mathbf{u})\in[0,1]$ controls the contribution of the darker rendered particles and their rims relative to the original background.

In stage (iii), we sequentially apply imaging effects to the blended image $\mathcal{I}^q(\mathbf{u})$ at all pixel locations $\mathbf{u}\in\Omega_I$ to reproduce the imaging characteristics of real E-TEM frames. First, \textit{imaging blur} smooths particle boundaries by replacing each pixel intensity with a Gaussian-weighted average of neighboring pixel intensities. Next, \textit{imaging noise} reproduces intensity fluctuations by introducing intensity-dependent Poisson noise followed by independent Gaussian noise. Then, \textit{intensity correction} adjusts the overall intensity distribution through normalization, exponentiation, and rescaling. Finally, \textit{detail sharpening} enhances local intensity variations and particle boundaries by adding back the difference between current image intensity and its Gaussian kernel-smoothed version. The resulting intensities $\mathcal{I}^{q}(\mathbf{u})$ are clipped to $[0,255]$ to obtain the final synthetic E-TEM image $I_q$, with $I_q(\mathbf{u})=\mathcal{I}^{q}(\mathbf{u})$ for $\mathbf{u}\in\Omega_I$. Details for image rendering are provided in the supplementary material Section S1.

\emph{Pseudo-GT mask generation:}
The binary pseudo-GT mask $M_q$ is constructed from the particle segmentation regions to ensure spatial alignment with the corresponding synthetic E-TEM image $I_q$. The mask is defined as
$M_q(\mathbf{u})
=
\mathbb{I}
\left[
\mathbf{u}\in
\bigcup_{m=1}^{N_q}\mathcal{S}_m^q
\right],
\mathbf{u}\in\Omega_I,$
where $\mathcal{S}_m^q$ denotes the segmentation region of particle $m$ at frame $q$. For newly simulated particles, $\mathcal{S}_m^q=\Omega_m^q$ represents the elliptical region defined by $\mathcal{P}_m^q$, while particles inherited from the initial real frame retain their manually annotated regions. The indicator function $\mathbb{I}[\cdot]$ assigns 1 to particle pixels and 0 to background pixels, which are displayed in black and white, respectively.

Now that we have described the physics-guided synthetic generation method, we proceed to describe how the synthetic videos will be used for fine-tuning SAM2, as illustrated in the overall workflow of Fig.~\ref{workflow}.

\subsubsection{Fine-Tuning SAM2 for Particle Videos}
\label{sec:HetNanoSAM2-fine tuning}

The synthetic videos and corresponding pseudo-GT masks are used to fine-tune SAM2 for heterogeneous nanoparticle segmentation. 
For each frame $q\geq1$, the SAM2 mask decoder produces a pixel-wise particle probability map $Y_q(\mathbf{u})\in[0,1]$, and the binary segmentation mask is obtained by thresholding:
\begin{equation}
\widehat{M}_q(\mathbf{u})
=
\mathbb{I}
\left[
Y_q(\mathbf{u})>\tau_{\mathrm{seg}}
\right],
\quad \mathbf{u}\in\Omega_I,
\end{equation}
where $\tau_{\mathrm{seg}}$ is the segmentation probability threshold.

In the fine-tuning framework, the manually annotated binary mask of the first frame provides the initial segmentation prompt. Subsequent frames are segmented automatically using preceding predicted binary mask through SAM2's prompt and memory mechanisms.

The \textit{particle-level tracking} module extracts individual particle detections from $\widehat{M}_q$ and associates them across frames. Using the resulting tracking records, the \textit{TC} module identifies and corrects temporally inconsistent particle appearances and disappearances. The corrected mask $\widetilde{M}_q$ is then incorporated into SAM2's prompt encoder and memory architecture to guide subsequent predictions, forming a closed loop between segmentation, tracking, and temporal correction.

\paragraph{Particle-level tracking}
\label{sec:multi-particle tracking method}

Although SAM2 supports memory-based video segmentation and tracking, its tracking depends on accurate prompt-based initialization and can struggle with densely distributed heterogeneous particles~\cite{ravi2025sam}. Its standard tracking outputs also require further processing to obtain the particle-level measurements needed for quantitative analysis~\cite{ravi2025sam}. We therefore introduce a particle-level tracking module built on the SAM2 backbone to identify particles from predicted segmentation masks, associate them across frames, and record their morphological and spatial characteristics.

For each frame $q$, connected-component analysis is applied to the predicted binary mask $\widehat{M}_q$ to obtain the detection set
$\mathcal{D}_q=\{\mathbf{p}_1^q,\ldots,\mathbf{p}_{K_q}^q\},$
where $K_q$ is the number of detected particles. For $i=1,\ldots,K_q$, the $i$th detection is represented as
$\mathbf{p}_i^q=(\mathbf{u}_i^q,A_i^q,d_i^q,\mathbf{b}_i^q,\mathbf{e}_i^q),$
whose entries denote the particle's centroid, segmented area, equivalent diameter, bounding box, and fitted ellipse parameters, respectively. Specifically,
$\mathbf{b}_i^q=(x_i^q,y_i^q,w_i^q,h_i^q)$
specifies the top-left corner and the width and height of the axis-aligned bounding box, in pixels. The ellipse descriptor
$\mathbf{e}_i^q=(x_{e,i}^q,y_{e,i}^q,\ell_{1,i}^q,\ell_{2,i}^q,\theta_i^q)$
stores the fitted ellipse center in full-image coordinates, two full axis lengths in pixels, and orientation angle in degrees.

The active track state at frame $q$ are denoted by
$\mathcal{T}_q=\{\mathbf{T}_1^q,\ldots,\mathbf{T}_{J_q}^q\},$
where $J_q$ is the number of active tracks. Each track $\mathbf{T}_j^q$ has a unique, persistent particle identifier $\mathrm{ID}_j$, stores the latest measurements (detection), and its history $\mathcal{H}_j$ records observations across frames and physical time.

Before matching detections with tracks, track centroids are adjusted for global image drift estimated using OpenCV's built-in Fourier-based phase correlation function~\cite{kuglin1975phase,szeliski2011computer}. The matching cost between detection $\mathbf{p}_i^q$ and track $\mathbf{T}_j^q$ combines centroid displacement, relative area variation, and shape variation, defined as:
\begin{equation}
\begin{aligned}
\Phi_{ij}
=&\,
\eta_d
\left\|
\mathbf{u}_i^q
-
\widehat{\mathbf{u}}_j^q
\right\|_2
+
\eta_A
\frac{
\left|
A_i^q-A_j^{\ell_j}
\right|
}{
\max(A_j^{\ell_j},1)
}
\\
&+
\eta_{\chi}
\left|
\chi_i^q-\chi_j^{\ell_j}
\right|,
\end{aligned}
\end{equation}
where $\widehat{\mathbf{u}}_j^q$ is the drift-adjusted centroid predicted for track $j$ at frame $q$, $\ell_j<q$ is its most recent detection frame, and $\chi$ is the fitted ellipse aspect ratio. The weights $\eta_d$, $\eta_A$, and $\eta_{\chi}$ control the contributions of the three terms.

Because particle motion between consecutive frames is limited, we prioritize spatial proximity by setting $\eta_d$ higher than $\eta_A$ and $\eta_{\chi}$, and we use a computationally efficient greedy matching strategy. Specifically, pairs with centroid distances exceeding $d_{\max}$ are excluded, and the remaining pairs are considered in ascending cost order. A pair is accepted only if neither its detection nor its track has already been matched, ensuring one-to-one correspondence.

Matched tracks are updated with the current measurements, while unmatched detections initialize new tracks, indicating potential particle appearances. Unmatched tracks remain active for up to $t_{\max}$ consecutive frames to accommodate temporary detection failures and preserve particle identities. Tracks exceeding this tolerance are terminated, indicating potential particle disappearances.

For each track $\mathbf{T}_j^q$ matched to detection $\mathbf{p}_i^q$, the updated track state is represented as
$\mathbf{T}_j^q
=
\left(
\mathrm{ID}_j,
\mathbf{u}_i^q,
A_i^q,
d_i^q,
\mathbf{b}_i^q,
\mathbf{e}_i^q,
d_{i,5\mathrm{NN}}^q,
\rho_i^q,
\mathcal{H}_j
\right).$
We include two descriptors of the local particle population.  $d_{i,5\mathrm{NN}}^q$ is a five-nearest-neighbor (5NN) distance computed from the detected centroids in frame $q$, while $\rho_i^q$ contains the Gaussian-kernel-smoothed particle area-density value at its centroid $\mathbf{u}_i^q$. The observation is then appended to $\mathcal{H}_j$.

The tracking output $\{\mathcal{T}_q\}_{q=0}^{N_{\mathrm{frame}}-1}$ provides temporal records of particle position, size, shape, spatial properties, and appearance/disappearance events, supporting quantitative E-TEM monitoring and analysis, and the subsequent TC module.

\begin{figure*}[t]
\centering
\includegraphics[trim = 0 0.5cm 0 0, width=6.6in]{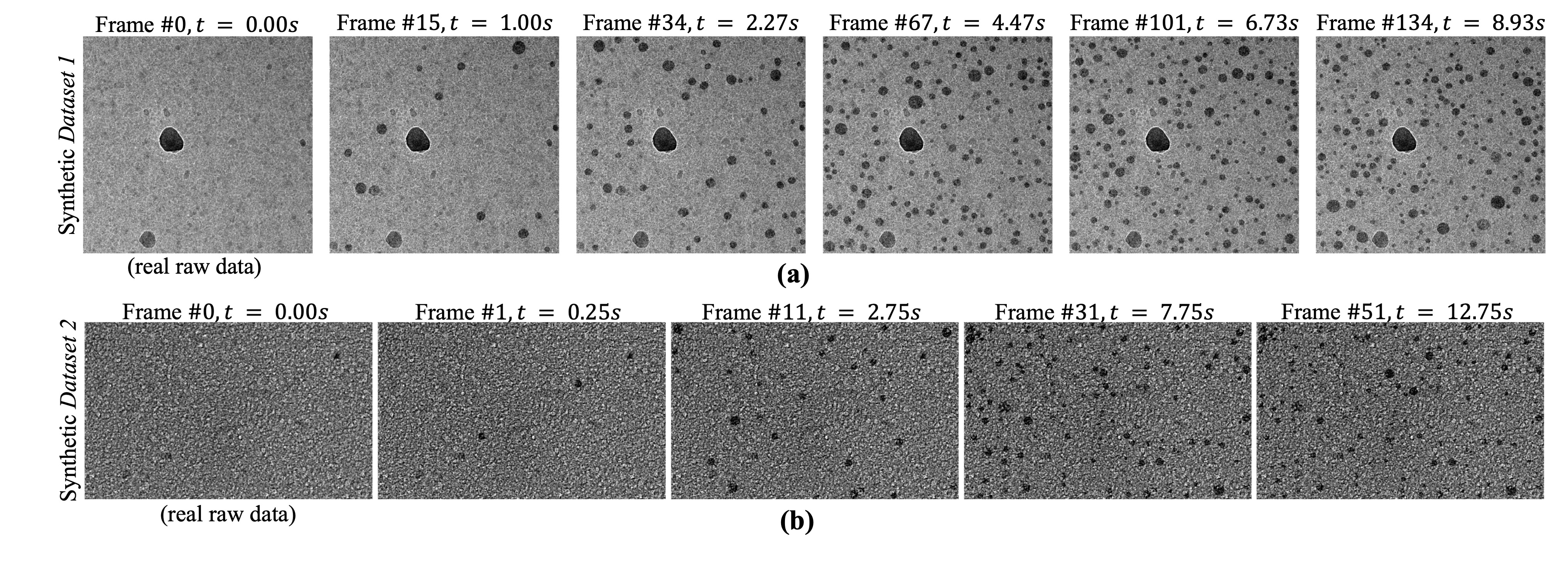}
\vspace{-.48cm}
\caption{Representative frames from two generated-synthetic heterogeneous E-TEM-like videos. (a) Synthetic \textit{Dataset 1}. (b) Synthetic \textit{Dataset 2}. }
\vspace{-.5cm}
\label{syn_data}
\end{figure*}

\paragraph{Temporal control (TC) module}
\label{sec:temporal correction}

Minor changes in environmental imaging conditions, such as a sudden increase in mean image intensity accompanied by reduced particle boundary contrast, can cause isolated missed or spurious detections. To correct these, the TC module combines particle-tracking histories with neighboring-frame segmentation predictions. Starting from the third frame, it examines each three-frame window $(q-2,q-1,q)$, with 1 and 0 indicating detection and non-detection, respectively. The patterns $(1,0,1)$ and $(0,1,0)$ flag potential false disappearances and appearances in the middle frame $q-1$.

To compensate for global image drift, neighboring probability maps are aligned to frame $q-1$ using OpenCV's translation-based affine warping functionality~\cite{szeliski2011computer}, i.e.,
$\widetilde{Y}_{a\rightarrow q-1}
=
\mathcal{A}
\left(
Y_a;
\boldsymbol{\delta}_{a\rightarrow q-1}
\right),
 a\in\{q-2,q\},$
where $\boldsymbol{\delta}_{a\rightarrow q-1}$ is the displacement estimated by phase correlation as described above, and $\mathcal{A}$ denotes the warping operation.  
During warping, bilinear interpolation is used to resample the continuous probability values.

\emph{False disappearance correction:}
For a particle exhibiting $(1,0,1)$, a candidate region $R_i$ is defined as the union of its bounding-box regions in frames $q-2$ and $q$. Using the neighboring probability maps aligned to frame $q-1$, we quantify ``support'' for particle existence as
\begin{equation}
S_{q-1}^{\mathrm{exist}}(R_i)
=
\min
\left\{
\overline{\widetilde{Y}}_{q-2\rightarrow q-1}(R_i),
\overline{\widetilde{Y}}_{q\rightarrow q-1}(R_i)
\right\},
\end{equation}
where
$\overline{\widetilde{Y}}_{a\rightarrow q-1}(R_i)
=
\frac{1}{|R_i|}
\sum_{\mathbf{u}\in R_i}
\widetilde{Y}_{a\rightarrow q-1}(\mathbf{u})$,
for $a\in\{q-2,q\}$, denotes the mean segmentation confidence within $R_i$ in the aligned neighboring frame. Taking the minimum requires support from both neighboring frames.

A false disappearance is flagged when this ``support'' exceeds the middle-frame's mean segmentation confidence ($\overline{Y}_{q-1}(R_i)$, computed the same way as above) by a predefined threshold $\gamma_{\mathrm{exist}}$, i.e., 
$S_{q-1}^{\mathrm{exist}}(R_i)
-
\overline{Y}_{q-1}(R_i)
>
\gamma_{\mathrm{exist}},$
the missing region is then restored using the pixel-wise minimum of the two aligned neighboring probability maps within $R_i$.

\emph{False appearance correction:}
For a particle exhibiting $(0,1,0)$, $R_i$ is its detected connected component in frame $q-1$. ``Support'' for particle absence is measured as:
\begin{equation}
S_{q-1}^{\mathrm{abs}}(R_i)
=
\min
\left\{
1-\overline{\widetilde{Y}}_{q-2\rightarrow q-1}(R_i),
1-\overline{\widetilde{Y}}_{q\rightarrow q-1}(R_i)
\right\}.
\end{equation}
If $S_{q-1}^{\mathrm{abs}}(R_i)>\gamma_{\mathrm{abs}}$, where $\gamma_{\mathrm{abs}}$ is a predefined threshold, the detection is classified as a false appearance and its region is removed from the middle-frame probability map.

After correction, the probability map $\widetilde{Y}_{q-1}$ for middle frame $q-1$ is thresholded at $\tau_{\mathrm{seg}}$ to obtain $\widetilde{M}_{q-1}$. The corrected mask updates SAM2's prompt and memory representations for subsequent predictions, completing the feedback loop between segmentation, tracking, and temporal correction to reduce frame-wise ``twinkling'' in segmentation and tracking results.

\section{Results and Discussion}
\label{sec:results and discussion}

We evaluate HetNanoSAM2 on both real-world E-TEM videos and synthetic E-TEM-like videos generated from our proposed generator. 
For each video, HetNanoSAM2 produces frame-wise segmentation binary masks and particle-level tracking records.

\subsection{Benchmarks and Evaluation Metrics}
\label{sec:eval metrics and benchmarks}

We compare HetNanoSAM2 with five representative baselines: 
(1) supervised U-Net~\cite{vyas2022tutorial}; 
(2) zero-shot SAM2 \cite{ravi2025sam}; 
(3) zero-shot SAM2 using a fixed $80\times80$ grid prompt; 
(4) zero-shot SAM2 using a fixed bounding-box prompt manually selected from the initial frame; and 
(5) a classical image-processing method with frame-wise parameter tuning~\cite{qian2017identifying,aziz2020machine}. 
HetNanoSAM2 and supervised U-Net are both trained on 20 synthetic heterogeneous videos for each dataset. For \textit{Dataset 1}, 
we adopt a frame rate of 15~fps, generating 135 frames over 9~s per video,
for a total of 2,700 training images. For \textit{Dataset 2}, the synthetic videos follow the frame rate of the corresponding real video ($f_{\mathrm{fps}}=4$~fps), with each video containing 52 frames spanning 0--12.75~s, yielding
1,040 training images.

Segmentation performance is evaluated through both visual comparison and quantitative particle- and pixel-level metrics. 
For particle-level evaluation, predicted particles are matched one-to-one with reference particles based on centroid distance. Reference centroids for the E-TEM video in \textit{Dataset 1} are obtained from manual annotations, while the synthetic dataset provides pseudo-GT particle masks and corresponding centroids. \textit{Dataset 2} only has annotated reference centroids of the last frame,
so we primarily rely on visual evaluation.

For \textit{Dataset 1}, particle-level evaluation focuses on two physically meaningful metrics: 
areal density 
and 5 nearest neighbour (5NN) distance. These metrics characterize local particle concentration and spatial alignment, respectively. Time-averaged values of these metrics are compared against reference values derived from manually annotated particle centroids to assess how well each method captures nanoparticle population evolution and spatial organization.

We additionally examine particle-count trajectories to assess population-level temporal consistency. Notably, for \textit{Dataset 1}, the manually annotated count trajectory is used to construct the physics-informed synthetic data generator. Consequently, numerical agreement with this trajectory does not constitute an independent validation of particle-count accuracy. We therefore focus on the physical plausibility of the predicted temporal evolution, particularly the presence of spurious frame-to-frame fluctuations. For additional validations, a sensitivity analysis on \textit{Dataset 1} is presented in Section S4 (supplementary material) to evaluate the effects of SAM2 fine-tuning, heterogeneous synthetic data generator, and the TC module. 

For synthetic data, particle detection is evaluated using centroid-based particle detection precision (PDP) and recall (PDR), while size and shape agreement is assessed using Intersection over Union (IoU) and Dice scores for matched particles. These overlap metrics reflect agreement with ellipse-based pseudo-GT masks. The exact definitions of these metrics and the corresponding synthetic data evaluation results are deferred to Section S5 in the supplementary material.

\begin{figure}
\centering
{\includegraphics[width=3.3in]{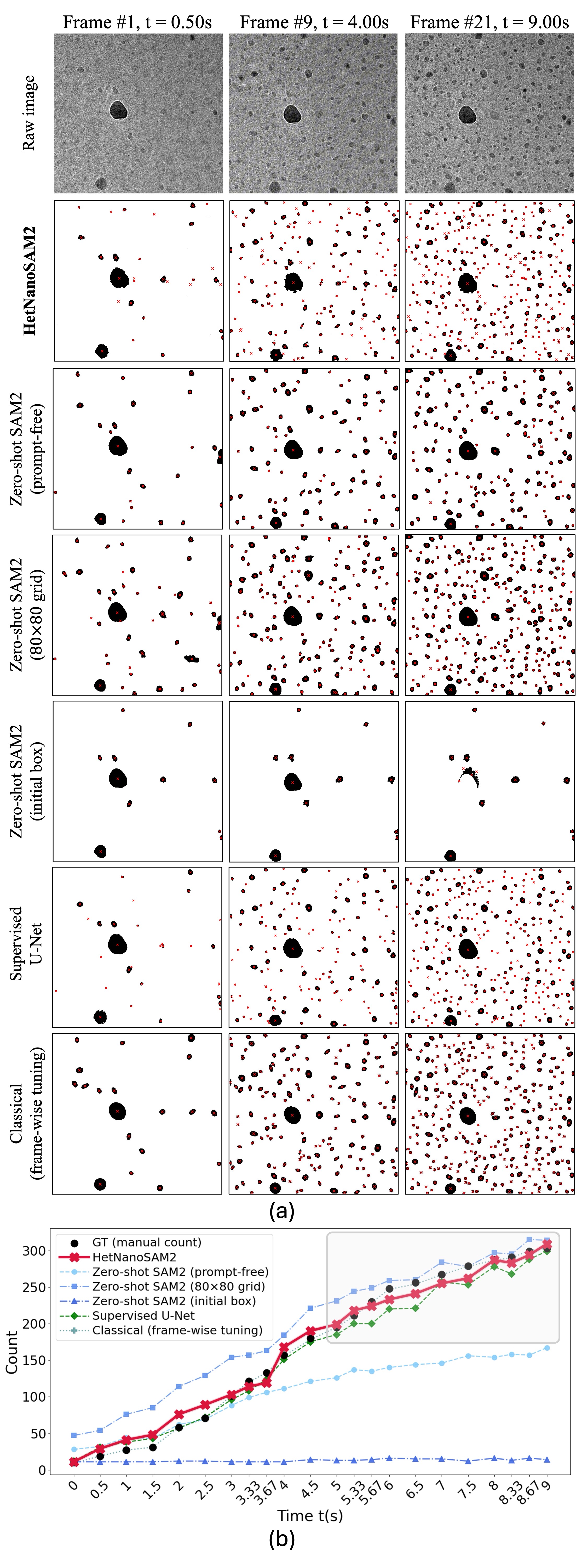}}
\vspace{-.2in}
\caption{Segmentation results on the real-world heterogeneous E-TEM dataset. 
(a) Binary segmentation results on representative frames from the early, middle, and later stages. Red ``x'' indicating particle centroids.
(b) Particle count over the 9~s sequence. The shaded region highlights the improved temporal consistency of HetNanoSAM2 compared with supervised U-Net.}
\label{real_seg_compares}
\end{figure}

\subsection{Results on Real-World Heterogeneous Data}
\label{sec:real_results_compare with baselines}

\subsubsection{Synthetic Data Generation Results}

Fig.~\ref{syn_data} shows representative frames from two generated-synthetic heterogeneous E-TEM-like videos, corresponding to (a) \textit{Dataset 1} and (b) \textit{Dataset 2}, suggesting realistic heterogeneity in particle size, shape,
contrast, spatial distribution, and temporal evolution.

\subsubsection{Segmentation Results on \textit{Dataset 1}}
Fig.~\ref{real_seg_compares} compares HetNanoSAM2 with the baseline methods on \textit{Dataset 1}. 
Fig.~\ref{real_seg_compares}(a) shows that HetNanoSAM2, supervised U-Net, and the frame-wise tuned classical method achieve satisfactory segmentation performance. Yet, the classical method 
tends to produce over-simplified elliptical
particle geometries. 
In contrast, zero-shot SAM2 better preserves the complex boundaries of successfully detected particles. However, its prompt-free configuration substantially under-segments particles, particularly as particle density and heterogeneity increase, whereas its grid-prompted configuration exhibits noticeable over-segmentation, especially during the early stages.

Fig.~\ref{real_seg_compares}(b) shows that HetNanoSAM2 and supervised U-Net produce particle counts closest to the manually labeled reference. The frame-wise tuned classical method also closely follows the reference counts, as its parameters are adjusted using frame-specific information. However, supervised U-Net exhibits frequent count fluctuations after approximately 5~s. In contrast, HetNanoSAM2 maintains a smoother and more realistic increasing trend. 
In \textit{Dataset 1}, the observation window begins immediately after acetylene introduction at 750 °C. The rising count therefore measures how rapidly distinct catalyst particles become visible following the change in gas environment. Prior E-TEM observations of this catalyst system showed that dewetting continued upon acetylene introduction \cite{bedewy2016measurement}. The visible-particle count thus provides a measure of the evolving catalyst population, while determining which particles subsequently nucleate CNTs requires a separate observation of CNT growth. Results show that the remaining SAM2 baselines exhibit larger systematic errors. Zero-shot SAM2 with grid prompts tends to overestimate particle counts, whereas its prompt-free configuration increasingly misses particles as the sequence becomes denser. The fixed-box configuration yields nearly constant particle counts, highlighting the limitations of propagating a fixed initial prompt as the particle population evolves.

\subsubsection{Temporal Consistency and Particle Shape}
\label{sec:real_temporal_shape}

\begin{figure*}[!t]
\centering
{\includegraphics[width=7in]{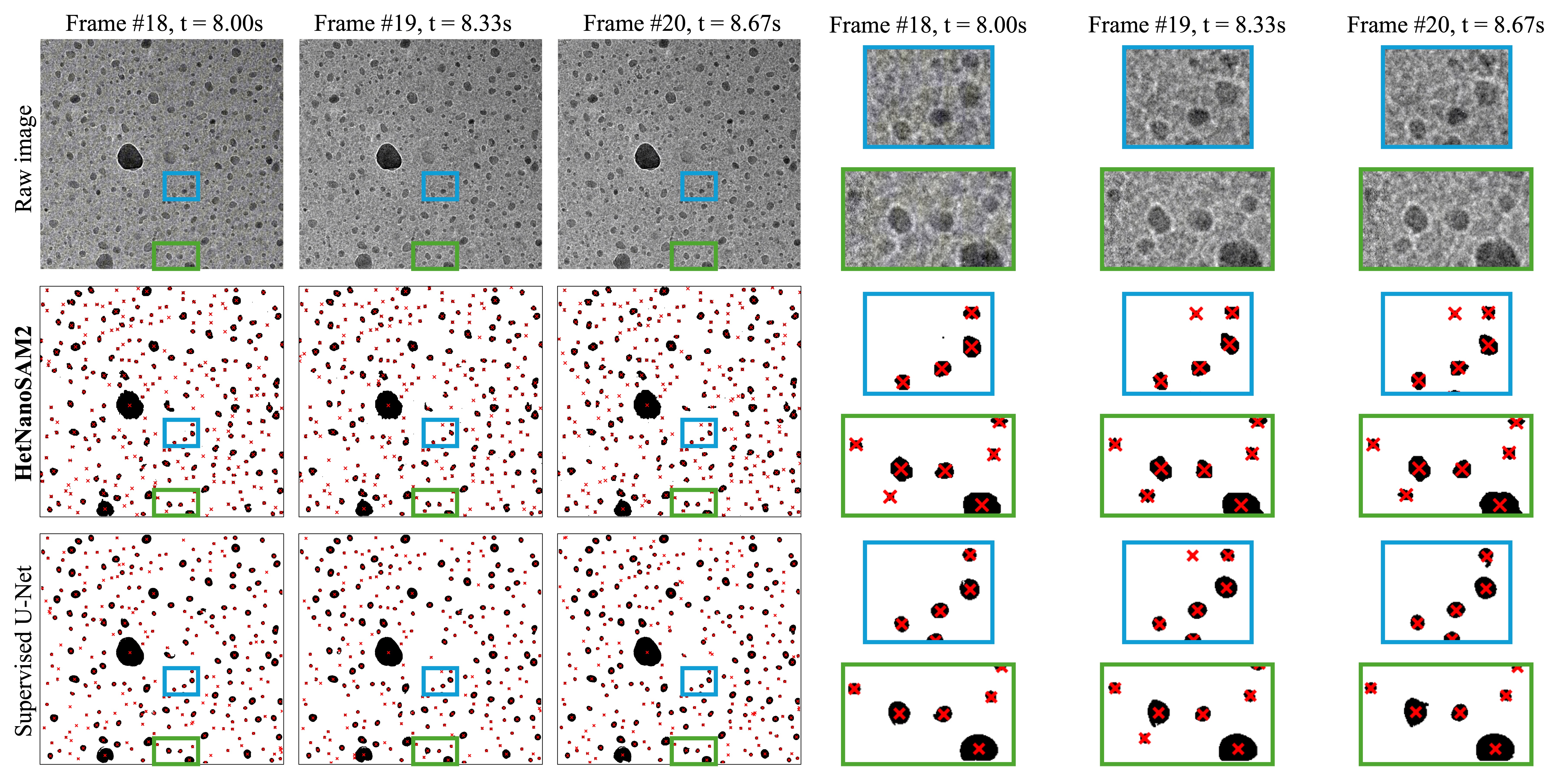}}
\caption{Temporal comparison from frame \#18 to frame \#20 ($t=8.00$--$8.67$ s) between HetNanoSAM2 and supervised U-Net on the real-world heterogeneous E-TEM dataset. Corresponding enlarged regions highlight examples where HetNanoSAM2 is able to capture particle appearance and maintain
temporal consistency, whereas supervised U-Net exhibits missed
particle appearances and false disappearances (``twinkling'').}
\vspace{-.2in}
\label{real_seg_compare_with_Unet_temporal}
\end{figure*}

\begin{figure}[!t]
\centering
{\includegraphics[width=3.3in]{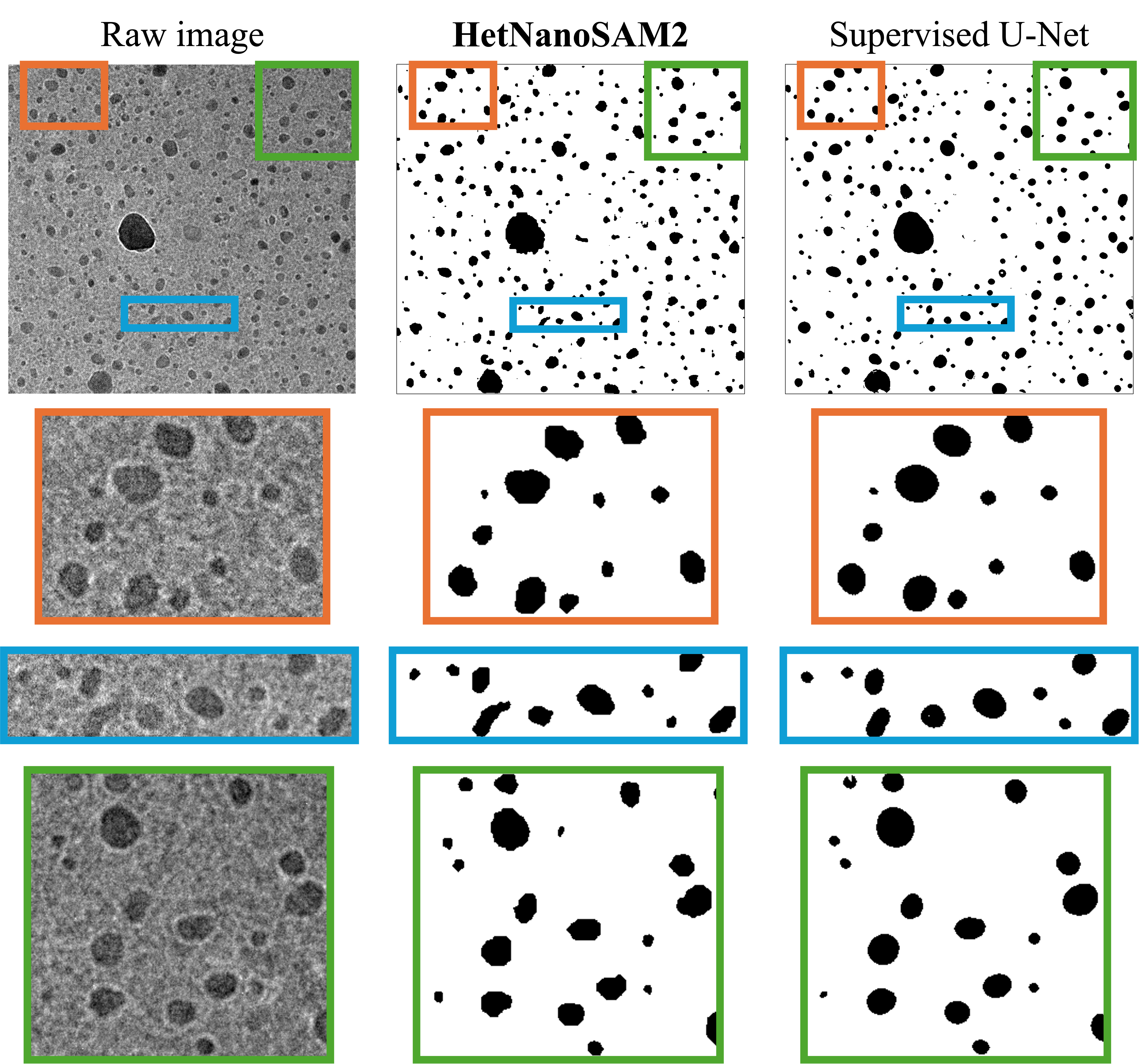}}
\caption{Segmentation results on the final frame (\#21), comparing HetNanoSAM2 with supervised U-Net on the real-world heterogeneous E-TEM dataset. Enlarged regions illustrating differences in particle shape and boundary estimation.}
\vspace{-.2in}
\label{real_seg_compare_with_Unet_shape}
\end{figure}

Fig.~\ref{real_seg_compare_with_Unet_temporal} presents representative segmentation results from three consecutive frames (\#18 to \#20, $t=8.00$--$8.67$~s), comparing the temporal consistency of HetNanoSAM2 and supervised U-Net.
In the blue-box region, both methods correctly detect a newly appearing particle near the top center of the frame at $t=8.33$~s. However, supervised U-Net misses the particle in the subsequent frame ($t=8.67$~s), whereas HetNanoSAM2 maintains its detection.
In the green-box region, HetNanoSAM2 consistently detects the particle near the bottom-left corner across all three frames, while supervised U-Net detects it only at $t=8.33$~s. These examples demonstrate the improved temporal consistency of HetNanoSAM2 in 
reducing false disappearance (``twinkling'') events.

The green-box example also illustrates the consequence for kinetic analysis. A particle visible in all three frames would, from the U-Net detections alone, appear to emerge at 8.33~s and disappear by 8.67~s. Such errors can inflate both appearance and disappearance rates even when the net change in particle count is small. Maintaining particle identity across frames therefore matters when estimating how long individual particles remain observable during catalyst evolution.

Fig.~\ref{real_seg_compare_with_Unet_shape} further compares particle morphology. 
HetNanoSAM2 better preserves irregular particle boundaries, whereas supervised U-Net tends to generate over-smoothed elliptical masks. 
This behavior can be attributed to the synthetic training labels in which newly generated particles are represented by elliptical pseudo-GT masks. 
Because supervised U-Net learns directly from these masks, it tends to reproduce their geometric characteristics. 
HetNanoSAM2, in contrast, retains the pretrained representations of SAM2 while adapting only lightweight components, allowing more detailed boundary information to be preserved.

\subsubsection{Segmentation Results on \textit{Dataset 2}}

\begin{figure}
\centering
\includegraphics[width=3.6in]{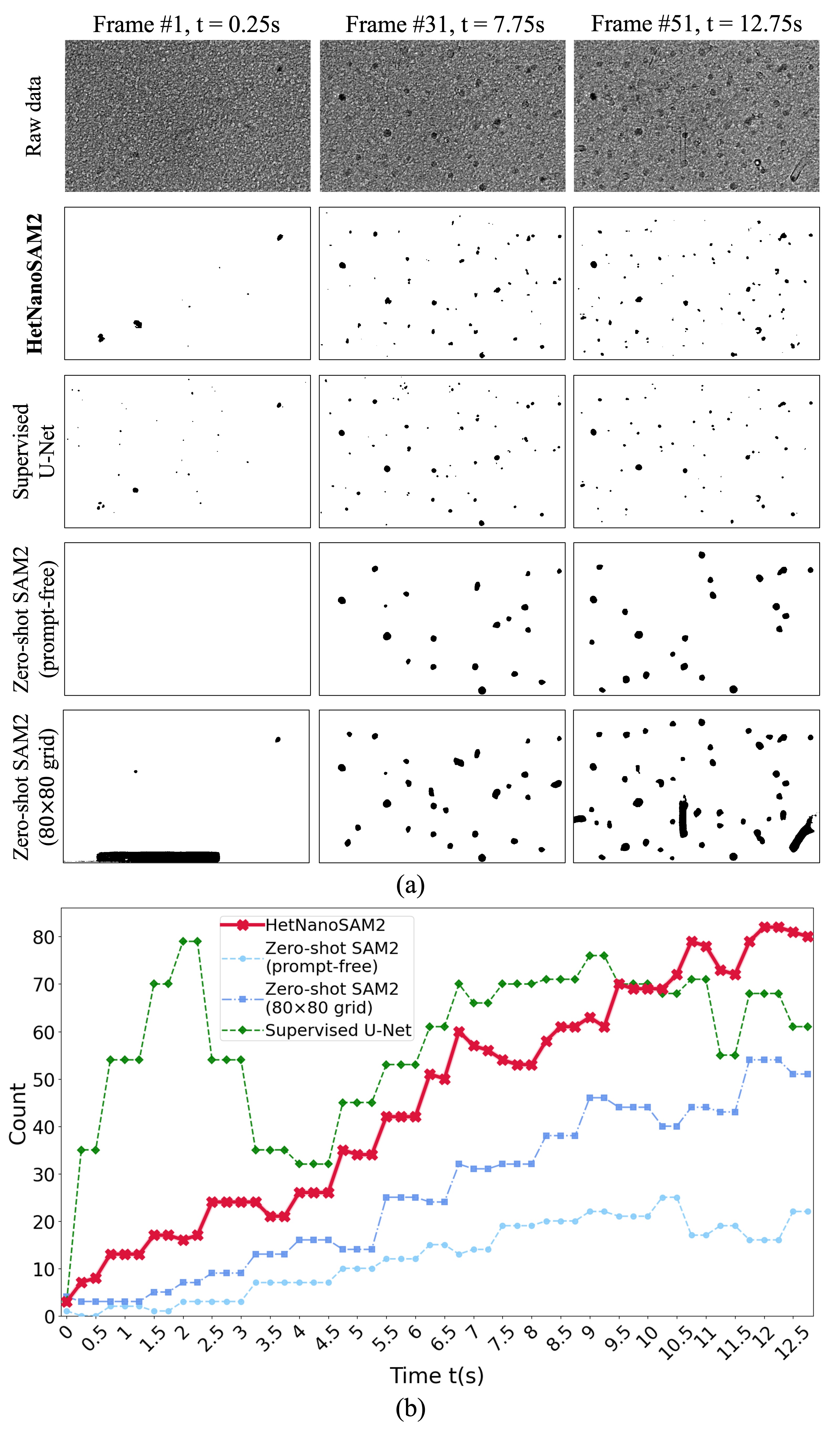}
\vspace{-.3in}
\caption{Segmentation results on the additional real-world E-TEM video compared with baseline methods. (a) Segmentation visualizations. (b) Particle counts over time.}
\vspace{-.1in}
\label{seg_add_video}
\end{figure}

\begin{figure}[ht]
\centering
\vspace{-.1in}
\includegraphics[width=3.5in]{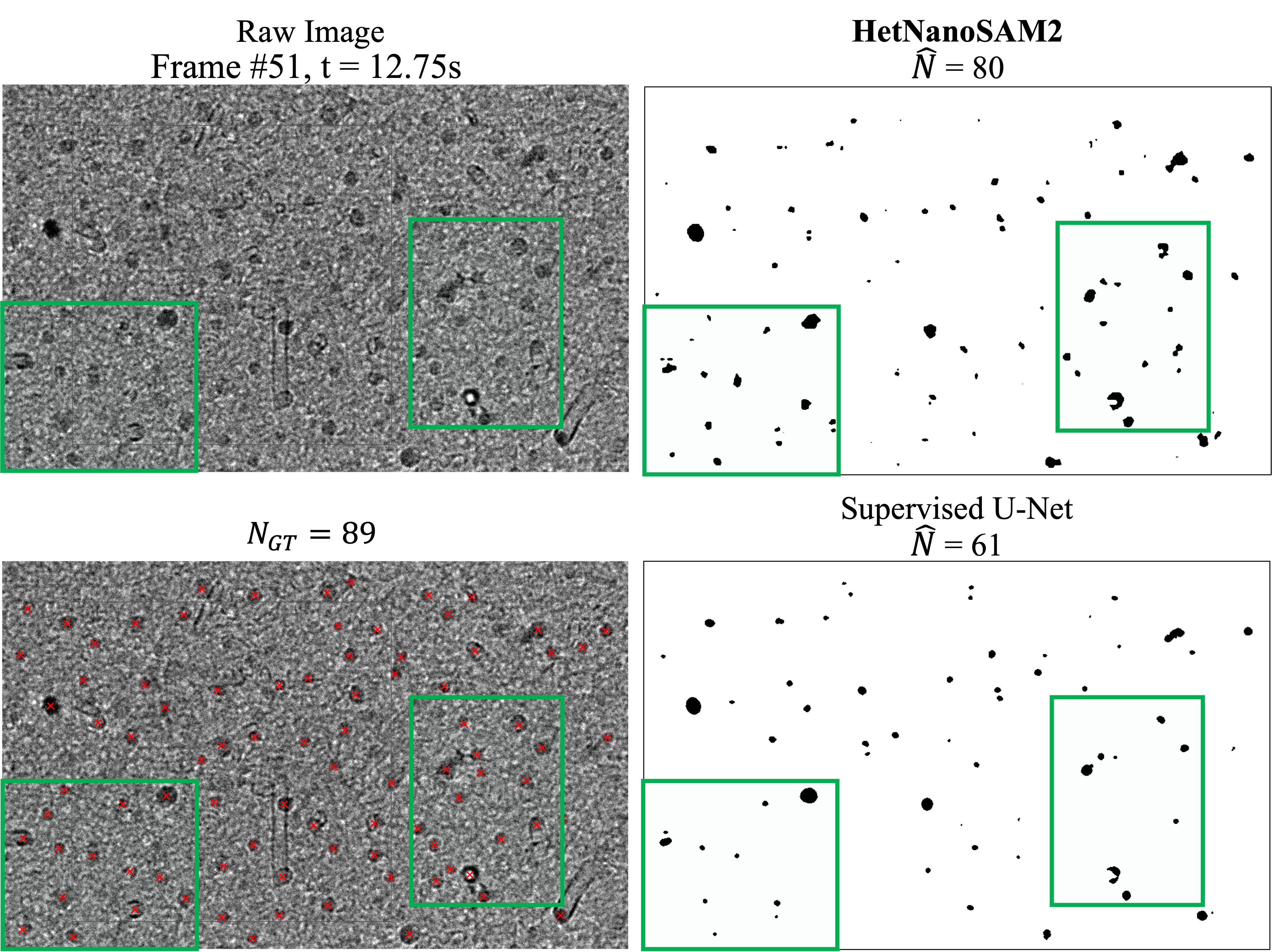}
\vspace{-.2in}
\caption{Zoomed-in segmentation comparison between HetNanoSAM2 and supervised U-Net on the final frame of the additional real-world E-TEM video. Green boxes highlight example regions where HetNanoSAM2 more accurately captures the presence of particles than supervised U-Net.}
\vspace{-.2in}
\label{seg_add_video_zoom_in}
\end{figure}

To evaluate the generalization of HetNanoSAM2, we further apply it to \textit{Dataset 2}. 
Fig.~\ref{seg_add_video} compares the segmentation and particle-count results. HetNanoSAM2 provides more accurate and temporally consistent segmentation than the baseline methods. Supervised U-Net exhibits substantial over-segmentation during the early stage, whereas zero-shot SAM2 substantially under-segment the particles. A zoomed-in comparison between HetNanoSAM2 and supervised U-Net on the final frame is shown in Fig.~\ref{seg_add_video_zoom_in}. As highlighted by the green boxes, HetNanoSAM2 more accurately captures particles that are missed by supervised U-Net. On the annotated final frame of \textit{Dataset 2}, HetNanoSAM2 detected 80 particles and supervised U-Net detected 61, compared with the manual count of 89 (Fig.~\ref{seg_add_video_zoom_in}). This second experiment extends the evaluation to a different catalyst preparation history and gas environment. 
Further improvements may be achieved by adjusting the particle-size scales and image-rendering parameters of the synthetic data generator to better match the characteristics of the target E-TEM video, potentially improving the accuracy of particle size and shape segmentation.

\begin{table}[t!]
\centering
\caption{Time-averaged 
and kernel-smoothed areal density ($10^{-3}$ particles/nm$^2$) at particle centroids and 5NN distance (nm). 
GT = ground truth centroid labels, P = HetNanoSAM2, and B = supervised U-Net. Bold values indicate best results.}
\label{tab:time_interval_metrics_v2}
\renewcommand{\arraystretch}{1.15}
\setlength{\tabcolsep}{5pt}
\small
\begin{tabular}{l|ccc|ccc}
\toprule
\multirow{2}{*}{\textbf{Time interval}}
& \multicolumn{3}{c|}{\textbf{Areal density ($\times 10^{-3}$)}}
& \multicolumn{3}{c}{\textbf{5NN distance}} \\
\cmidrule(lr){2-4}
\cmidrule(lr){5-7}
& GT & P & B & GT & P & B \\
\midrule
0--1 s
& 0.518 & 0.669 & \textbf{0.659}
& 75.50 & 64.73 & \textbf{68.56} \\

1--2.5 s
& 0.910 & 1.232 & \textbf{1.004}
& 43.83 & 34.76 & \textbf{41.44} \\

2.5--3.33 s
& 1.647 & \textbf{1.640} & 1.561
& 27.99 & \textbf{28.07} & 28.98 \\

3.33--4 s
& 2.129 & \textbf{2.149} & 1.967
& 23.90 & \textbf{23.66} & 24.98 \\

4--5 s
& 2.757 & \textbf{2.833} & 2.513
& 20.30 & \textbf{19.67} & 21.14 \\

5--5.67 s
& 3.208 & \textbf{3.201} & 2.864
& 18.65 & \textbf{18.61} & 19.94 \\

5.67--6.5 s
& 3.647 & \textbf{3.419} & 3.127
& 17.45 & \textbf{17.95} & 19.04 \\

6.5--7.5 s
& 3.936 & \textbf{3.725} & 3.566
& 16.78 & \textbf{17.19} & 17.67 \\

7.5--8.33 s
& 4.133 & \textbf{4.064} & 3.879
& 16.36 & \textbf{16.49} & 16.76 \\

8.33--9 s
& 4.288 & \textbf{4.284} & 4.099
& 16.09 & \textbf{16.12} & 16.41 \\

\bottomrule
\end{tabular}
 \vspace{-.5cm}
\end{table}

\subsubsection{Nanoparticle Population Characterization}
\label{sec:engineering implications}
Beyond segmentation quality, E-TEM video analysis should recover physically meaningful quantities that characterize nanoparticle population dynamics and spatial organization, supporting the automated assessment of nanomanufacturing process quality. We therefore evaluate HetNanoSAM2 using 
(kernel-smoothed) areal density and 5NN distance. Areal density characterizes local particle concentration, whereas 5NN distance quantifies local particle spacing. Table~\ref{tab:time_interval_metrics_v2} reports time-averaged values of each. 
Reference values derived from manually labeled particle centroids (GT, short for Ground Truth) are compared with estimates from HetNanoSAM2 (P, short for Proposed) and supervised U-Net (B, short for Benchmark).

Both methods capture the overall increase in areal density and decrease in 5NN distance. Supervised U-Net provides closer estimates of both metrics during the initial period (0--2.5~s), whereas HetNanoSAM2 agrees more closely with the manual reference in subsequent periods. During the final interval (8.33--9~s), HetNanoSAM2 closely matches the reference for both areal density ($4.284\times 10^{-3}$ versus $4.288\times 10^{-3}$~particles/nm$^{2}$) and 5NN distance (16.12 versus 16.09~nm).

Table II also illustrates how measurement error can affect the inferred time at which the catalyst population reaches a specified spacing. For example, if an interval-averaged 5NN distance below 20 nm were selected as a monitoring criterion, HetNanoSAM2 would first satisfy it in the 4--5~s interval (19.67~nm). The manual reference remains just above the criterion in that interval (20.30~nm) and first falls below it in the 5--5.67~s interval (18.65~nm). Thus, although the estimated and reference spacings agree within 0.03~nm in the final interval, they identify different intervals for this illustrative threshold crossing.

A direct scientific use of these measurements is to compare catalyst pretreatment recipes \cite{Lee_2021_boosting}. For example, in experiments varying the duration of the H\textsubscript{2} hold at fixed temperature and subsequent acetylene pressure, the density and spacing trajectories could reveal whether pretreatment changes the time required to reach a specified catalyst population after acetylene admission. Independently measuring the density of CNTs that subsequently nucleate in the same fields of view would establish whether reaching that particle population predicts the desired growth outcome. Such a relationship could guide selection of the H\textsubscript{2} hold duration for unprecedented process control in decoupled recipes \cite{Lee_2019_decoupling}.

\section{Conclusion and Future Improvement}
\label{sec:conclusion}

In this study, we proposed HetNanoSAM2, a framework combining physics-informed synthetic data generation, parameter-efficient SAM2 adaptation, particle-level tracking, and temporal correction for heterogeneous nanoparticle analysis in \textit{in-situ} E-TEM videos. It addresses three key data challenges for segmentation and tracking, including (i) background noise; (ii) particle heterogeneity in size, shape, and contrast; and (iii) temporal evolution. On \textit{Dataset 1}, HetNanoSAM2 improves noise--particle separation, detection across particle sizes, irregular boundary preservation, and short-term temporal consistency, yielding more accurate estimates of particle areal density and local spacing measured by 5NN distance. Evaluation on \textit{Dataset 2} provides additional evidence of generalizability.

For CNT process development, HetNanoSAM2 makes it possible to follow the buildup and spatial organization of a visible catalyst population during the first few seconds of precursor gas exposure. An immediate application is to compare how reproducibly different recipes reach a specified areal density and spacing across repeated runs and fields of view. A next step toward feedback control is to establish which of these measurements predicts subsequent CNT nucleation, then test whether adjusting acetylene pressure in response to the measured catalyst state improves the reproducibility of CNT density. Such a test would need to account for image-processing time, the one-frame delay introduced by temporal correction, and the gas-delivery response time.

Future work would also address limitations in synthetic realism and temporal reasoning. Most newly generated particles are represented by ellipse-based pseudo-GT masks.  
Non-elliptical geometries, greater boundary variability, more diverse contrast levels, and additional imaging artifacts could reduce the synthetic-to-real domain gap. Extending the TC module beyond three-frame correction to incorporate longer particle trajectories could improve appearance/disappearance estimation and identity consistency in cases of delayed appearance, temporary visibility loss, and prolonged segmentation errors.

Particle-level information is currently used mainly after segmentation. Incorporating local density, population evolution, neighborhood relationships, and physically plausible size changes directly into model adaptation could further reduce over-segmentation, splitting, and temporal inconsistencies. Finally, evaluation on larger and more diverse real E-TEM datasets spanning nanoparticle materials, magnifications, resolutions, particle densities, and imaging conditions is needed to assess robustness and generalizability beyond the limited sequences studied here.

\section*{Acknowledgments}
This research was supported by the National Science Foundation (NSF) under awards number 2414050 and 2414051.
While writing this manuscript, the authors used ChatGPT (OpenAI, GPT-6 Astra) to enhance the clarity, language, and grammar of certain statements. They subsequently reviewed and revised all material and take full responsibility for the published work.

\bibliographystyle{IEEEtran}
\bibliography{literature}

\vfill

\end{document}